\pdfoutput=1
\documentclass[11pt,a4paper]{article}
\usepackage[T1]{fontenc}
\usepackage[utf8]{inputenc}
\usepackage{newtxtext,newtxmath}
\usepackage[margin=2.3cm]{geometry}
\usepackage{amsmath,graphicx,booktabs,microtype,caption}
\usepackage[round,authoryear]{natbib}
\setcitestyle{aysep={}}
\usepackage[colorlinks,allcolors=black]{hyperref}
\begin{document}
\begin{center}
{\LARGE\bfseries A century of orbital decay points to strong tides in a red giant\par}\vspace{1.2em}
{\large Karan Akbari$^{1}$, Sayantan Bhattacharya$^{2}$ and Sudip Bhattacharyya$^{2}$\par}\vspace{.8em}
{\small $^{1}$St. Xavier's College, Mumbai, India\\
$^{2}$Department of Astronomy and Astrophysics, Tata Institute of Fundamental Research, 1 Homi Bhabha Road, Colaba, Mumbai 400005, India\\
Corresponding author: Karan Akbari (karanakbari14@gmail.com)\par}
\end{center}

\begin{abstract}
The tide that a companion raises on a red giant can shrink its orbit, but this has rarely been observed directly.
Here we follow a red giant and its hot companion, probably a white dwarf, through more than a century of eclipses on photographic plates and in modern photometry.
The orbital period fell by a tenth, from 1,392~days in 1905 to 1,248~days in 2023, the fastest sustained fractional decay known in any binary star not about to merge.
Of the mechanisms that we tested, only the tide, including lifted material that falls back, can explain most of this decay.
Standard theory gives 0.3 to 1.0 times the observed rate, depending on the radius of the giant, but the eccentric orbits of other luminous giants allow only tides 20 to 100~times weaker.
The decay is fast because the orbit is eccentric and the companion comes within about two giant radii, where tides may be more efficient than in wider binaries.
The decay also implies that the orbit is becoming circular, the first such evidence in a red giant binary.
Such tides partly determine which planets, including the Earth, survive when their star becomes a red giant.
\end{abstract}

\section{Introduction}
\label{sec:intro}

The tide that a close companion raises on a red giant controls how the orbit evolves.
In the convective envelope of the giant, turbulent motions turn the energy of the tidal flow into heat (dissipation; \citealt{Zahn1977}).
The orbit shrinks, and an eccentric orbit becomes circular (circularisation; \citealt{Hut1981}).
Models of binary evolution \citep{Hurley2002} and of planets \citep{Mustill2012}, which raise such tides on giants as well, rely on this.
In models of the ageing Sun, this tide and the Sun's mass loss decide whether the Earth survives \citep{Esseldeurs2026}.

The efficiency of the dissipation is uncertain.
When the tide varies much faster than the convective turnover, this efficiency falls steeply in some simulations \citep{Duguid2020,Duguid2026} and hardly at all in others \citep{Terquem2026,ZhouLai2026}.
In star clusters and in a large survey of the Milky Way the orbital eccentricities of giants are broadly as the standard theory expects \citep{Verbunt1995,PriceWhelan2018}.
The eccentric orbits of luminous giants in the Large Magellanic Cloud (LMC) allow only tides about 100~times weaker, even if they began very eccentric \citep{Nie2017}, and those of the descendants of nearby asymptotic giant branch (AGB) stars need tides about 10~times weaker than star clusters show \citep{Decin2026}.
Binaries with smaller giants \citep{Dewberry2025} point to tides stronger than the theory gives, and so may the circular orbit of $\pi^1$~Gruis \citep{Esseldeurs2025}.
The eccentricity of an orbit depends on how it began and on its whole history, but orbital decay can be measured while it happens.
We know of no red giant on an eccentric orbit whose orbital evolution has been securely measured.

BX~Monocerotis (BX~Mon) is a symbiotic binary, in which a hot component accretes from a red giant \citep{Bidelman1954,Viotti1986}.
The hot component is probably a white dwarf \citep{Dumm1998}, and the giant eclipses it once per orbit \citep{Iijima1985,Dumm1998}.
In 1940 Margaret Mayall found a period of 1,380~d on 887 Harvard plates of 1890 to 1940 \citep{Mayall1940}, whereas the radial velocities of the giant since 1988 give 1,259 to 1,290~d \citep{Fekel2000,Brandi2009}.
It was also suggested that the dips are not eclipses and that the brightness switched between two cycles on a fixed orbit \citep{Leibowitz2011}.
The orbit is eccentric although the giant rotates about once per orbit, so it was argued to be circularising \citep{Zamanov2007}, as was suspected of a few others \citep{Graczyk2018}.
Here we time its eclipses over 120~years, measure its orbit and the radius of the giant, and test which process drives the decay.

\section{Observations and measurements}
\label{sec:data}

\subsection{Data measured here and data from other sources}
\label{sec:sources}

For this work we measured the flux of BX~Mon on images of plates from Harvard, Bamberg and Hamburg, the times of all eclipses, the radial velocities of both stars in spectra of the ARAS database and of the FEROS spectrograph, and the strengths of the titanium oxide (TiO) bands.
The spectra themselves were taken by the ARAS observers and at the European Southern Observatory.
From catalogues, archives and papers we took the magnitudes of the other plates (Harvard catalogue), the photometry of the AAVSO, ASAS, ASAS-SN and \textit{Gaia}, the \textit{Gaia} positions and velocities, one velocity from APOGEE, earlier velocities of the giant \citep{Dumm1998,Fekel2000,Galan2014} and, as a check, ten read from a figure \citep{Brandi2009}, the infrared magnitudes of 2MASS and WISE, and the orbits and sizes of the giants with which we compare BX~Mon.

\subsection{Photometry on photographic plates}
\label{sec:plates}

\begin{figure}[!t]
\centering
\includegraphics[width=\textwidth]{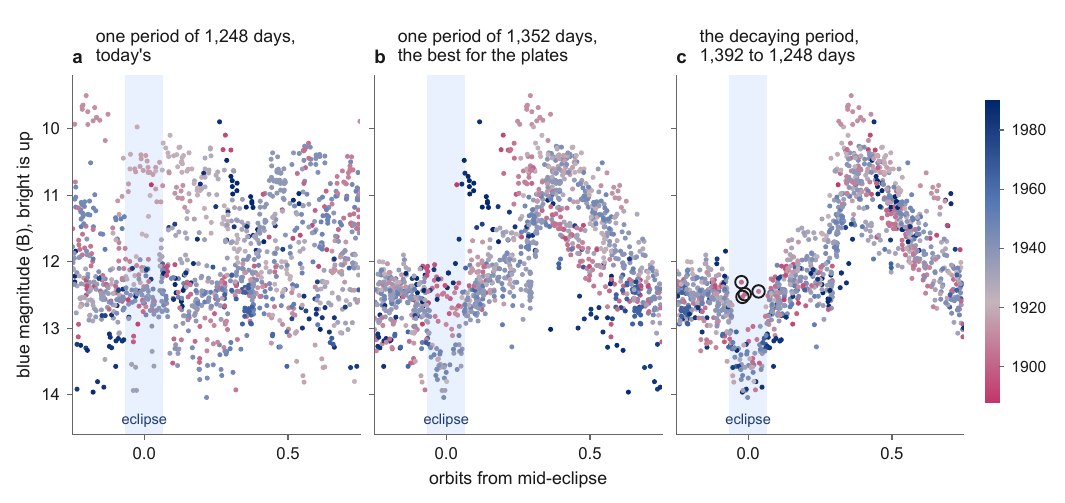}
\caption{The same photographic plates folded with three periods. Blue magnitude of BX~Mon on plates of 1888 to 1989 from Harvard, Bamberg and Hamburg (1,220 values, Section~\ref{sec:plates}), against the time from mid-eclipse in units of the orbit.
(a) A constant period of 1,248~d.
(b) A constant period of 1,352~d, the best single period for the plates.
(c) The decaying period of the fit.
The colour gives the year.
The shaded band is the eclipse.
Rings in (c) mark four shallow plates of 1902 and 1906 on which the star is not clearly detected (Section~\ref{sec:plates}).
The broad maximum to the right is the brightening after each periastron.
In (b) the plates after 1975 (dark blue) fall out of phase, and in (c) they do not.}
\label{fig:fold}
\end{figure}

The project Digital Access to a Sky Century @ Harvard (DASCH) lists a blue magnitude $B$ of BX~Mon on 1,347 plates taken between 1888 and 1989 \citep{Grindlay2012,Williams2025,Laycock2010,Tang2013}.
On the images of all 26 plates before 1954 for which DASCH gives $B=13.0$ or fainter, the star is faint.
On 8 of 25 plates without a catalogue value the star is present at its usual brightness.
Figure~\ref{fig:fold} shows 829 catalogue values that passed our checks, 65 magnitudes that we measured on the images, and our own flux measurements on 326 nights on which the flux exceeds twice its uncertainty.
Where a plate has both, our own measurement replaces the catalogue value.
On shallow plates the limit of twice the uncertainty favours upward noise.
Four plates show the star brighter than $B=12.6$ within 60~d of mid-eclipse (24 and 29~November and 10~December 1902, 8~December 1906).
They come from the smallest camera, no source stands out at the position of BX~Mon on the images, and the flux on each is only 1.6 to $1.9\sigma$ above that of the giant alone.
The three of 1902 together are $3.0\sigma$ above it, and the probability that noise gives such a run somewhere in our eclipses is 4\%.
All 13 measured plates within 72~d of the eclipse of 1903 together agree with the giant alone ($\chi^2/{\rm d.o.f.}=15.5/13$, with d.o.f.\ the degrees of freedom), as do all 72 such plates of all eclipses ($\chi^2/{\rm d.o.f.}=59/72$).

For the eclipses before 1952 (called old eclipses below) we measured the star again.
The set has 799 images and, for other plates, 929 values of the DASCH catalogue in 15 windows, one for each expected eclipse.
No plate is in both sets, and 46 of the catalogue values are from the same night as an image that we used.
Fourteen windows are 1,080 to 1,350~d long, nearly a whole orbit, and one is 880~d long, so an eclipse could be found far from its expected date.
The images carried random names, and all dates of a window were shifted by a hidden offset between $-150$ and $+150$~d, so the measurement was blind.
The position of BX~Mon was found from the surrounding stars.
The flux was summed inside an ellipse fitted to the mean image of the comparison stars, and it was calibrated on each plate with constant stars of $B=10.6$ to 15.3.
The flux of listed neighbours was subtracted.
We kept 404 images.
The others were lost because the star field could not be placed (246), BX~Mon lay outside the image (86), too few stars were visible (36), the plate was a double exposure (18), or for smaller reasons (9).
Plates that are too shallow to show the star stay in the set with their noise.
Constant stars measured in the same way scatter by 1.04 times their uncertainties.
The procedure was fixed before the first measurement, apart from a few changes made while the dates were still hidden, and we unblinded the dates only after the eclipse times had been fixed.
The new images alone find four of the eleven eclipses (1903, 1914, 1921 and 1940), and the others need the catalogue values.

\subsection{Times of the eclipses}
\label{sec:times}

The flux during an eclipse is
\begin{equation}
\ell(t)=\ell_{\rm g}+\ell_{\rm h}(t)\,v(t-t_{\rm mid}),
\label{eq:light}
\end{equation}
where $\ell_{\rm g}$ is the flux of the giant alone, $\ell_{\rm h}$ the flux of the hot component, and $v$ its visible fraction, which is 1 outside the eclipse, 0 inside, and changes linearly during ingress and egress.
The time of mid-eclipse $t_{\rm mid}$ is halfway between the two times of half flux.
Fluxes are in units of a star of $B=13$, and $\ell_{\rm g}$ is free between 0.35 and 0.70.
For the old eclipses the duration between these two times is free between 165 and 190~d, and ingress and egress each last 24 to 40~d.
The logarithm of $\ell_{\rm h}$ follows a damped random walk, a random variation that returns to a mean, so the hot component may fade intrinsically.
The probability of $t_{\rm mid}$ is computed in steps of one day, and all dates of the window are equally likely a priori.
We tested this on 8,400 simulated windows with the real dates and uncertainties, 4,800 with and 3,600 without an eclipse.
The 68\% ranges contained the true mid-eclipse in 68\% of cases.
The uncertainties of the real eclipses include the shifts of mid-eclipse for other choices in the photometry.
An eclipse is accepted if it is stronger than 95\% of the best false eclipses in windows without one.
Eleven of the 15 windows pass, and the eclipses of 1899, 1910, 1925 and 1936 are not found, because plates are missing at the decisive time.
No plate deep enough to show the star was taken from 106~d before to 94~d after mid-eclipse in 1910, from 148~d before to 31~d after that of 1936, and from 55 to 236~d after that of 1899, and only two shallow plates lie inside the eclipse of 1925.
We had measured the same plates before without blinding.
For three of these eclipses Table~\ref{tab:eclipses} gives the time from this non-blind photometry, and that of 1910 has no usable time in either set.
All eleven times agree with the non-blind photometry within their combined uncertainty.

The eight eclipses of 1976 to 2015 that we use were timed with the same kind of model from plates, from the light curves of the AAVSO, ASAS \citep{Pojmanski2002}, ASAS-SN \citep{Shappee2014,Kochanek2017} and \textit{Gaia}, and from spectra taken inside or outside the eclipse \citep{Iijima1985}, with the duration held at 175~d.
The eclipses of 2018, 2022 and 2025 enter the joint fit to all data (Section~\ref{sec:fit}) through the times of ingress and egress in the $B$, $g$ and $V$ bands.
The eclipses of 1990, 1994 and 2001 have poor coverage and are listed but not used.
Using all 30 eclipses changes the exponent $k$ of equation~(\ref{eq:clock}) by about 0.1 in a fit to the times alone.
The same method can be used for other wide binaries with eclipses on old plates.

\begin{table}[t]\centering\small\caption{Eclipses of BX~Mon, 1899 to 2025. Number of the eclipse, counted from 2018, date and Julian date of mid-eclipse, $1\sigma$ uncertainty, observed minus calculated time ($O-C$) from the fit, and whether the eclipse is used in the fit. The fit adds a scatter of 5~d for each eclipse.}\label{tab:eclipses}
\begin{tabular}{rlrrrl}\toprule Number & Date & Mid-eclipse (JD) & Uncertainty (d) & $O-C$ (d) & Used\\\midrule
$-$33 & 1899 Apr 19 & 2414764.0 & 53.6 & $+$51.2 & no \\
$-$32 & 1903 Jan 1 & 2416115.5 & 6.5 & $+$5.1 & yes \\
$-$31 & 1906 Oct 25 & 2417508.7 & 11.0 & $+$6.0 & yes \\
$-$29 & 1914 May 16 & 2420268.9 & 7.5 & $-$2.3 & yes \\
$-$28 & 1918 Jan 27 & 2421620.9 & 9.5 & $-$26.7 & yes \\
$-$27 & 1921 Nov 7 & 2423000.7 & 17.0 & $-$18.3 & yes \\
$-$26 & 1925 Aug 24 & 2424387.0 & 19.0 & $+$1.7 & no \\
$-$25 & 1929 May 21 & 2425752.9 & 10.0 & $+$6.1 & yes \\
$-$24 & 1933 Feb 8 & 2427112.3 & 12.0 & $+$9.0 & yes \\
$-$23 & 1936 Oct 8 & 2428450.0 & 8.6 & $-$4.9 & no \\
$-$22 & 1940 Jun 27 & 2429807.9 & 5.5 & $+$6.2 & yes \\
$-$21 & 1944 Mar 2 & 2431151.6 & 6.5 & $+$7.7 & yes \\
$-$20 & 1947 Oct 19 & 2432477.8 & 7.5 & $-$3.6 & yes \\
$-$19 & 1951 Jun 14 & 2433811.8 & 10.5 & $-$2.6 & yes \\
$-$16 & 1962 Mar 10 & 2437734.0 & 76.8 & $-$51.9 & no \\
$-$15 & 1966 Jan 29 & 2439155.0 & 69.1 & $+$54.1 & no \\
$-$12 & 1976 Sep 13 & 2443035.0 & 17.1 & $+$14.9 & yes \\
$-$11 & 1980 Mar 15 & 2444314.0 & 8.1 & $-$4.2 & yes \\
$-$10 & 1983 Sep 25 & 2445603.0 & 8.0 & $-$9.0 & yes \\
$-$9 & 1987 Apr 18 & 2446904.0 & 12.9 & $+$2.3 & yes \\
$-$8 & 1990 Dec 1 & 2448227.0 & 46.2 & $+$39.6 & no \\
$-$7 & 1994 Apr 23 & 2449466.0 & 17.0 & $-$3.0 & no \\
$-$5 & 2001 Apr 14 & 2452014.0 & 19.4 & $-$6.6 & no \\
$-$4 & 2004 Oct 19 & 2453298.0 & 5.0 & $+$7.6 & yes \\
$-$3 & 2008 Apr 9 & 2454566.0 & 9.7 & $+$9.5 & yes \\
$-$2 & 2011 Sep 11 & 2455816.0 & 7.0 & $-$2.8 & yes \\
$-$1 & 2015 Feb 24 & 2457078.0 & 4.5 & $+$0.7 & yes \\
0 & 2018 Jul 31 & 2458330.8 & 1.8 & $-$1.3 & yes \\
1 & 2022 Jan 2 & 2459581.5 & 1.6 & $-$1.7 & yes \\
2 & 2025 Jun 2 & 2460828.8 & 1.6 & $-$1.9 & yes \\
\bottomrule\end{tabular}\end{table}

\subsection{Radial velocities and band strengths}
\label{sec:velocities}

The radial velocities of the giant come from 45 spectra of the ARAS database \citep{Teyssier2019} taken from 2018 to 2026, two FEROS spectra \citep{Kaufer1999} of November 2004, 13 visits of \textit{Gaia}, one velocity from APOGEE \citep{Abdurrouf2022}, and published values \citep{Dumm1998,Fekel2000,Galan2014}.
Lines from the Earth's atmosphere fix the wavelength scale of the ARAS spectra.
Ten further velocities of the giant from 1999 to 2009 were read from a figure of \citet{Brandi2009}, in which one pixel is 0.16~km~s$^{-1}$ and 5~d.
We use them only as a check, because their dates follow from the printed phases and months and are good to about 6~d, and because the value of November 2004 lies 2.9~km~s$^{-1}$ below the FEROS spectra of the same month.
In the velocities of the giant alone, without any eclipse, the period changes by $-0.3\pm0.5$~d~yr$^{-1}$ without these ten values, by $-1.3\pm0.5$ with them and by $-0.9\pm0.5$ if that of November 2004 is left out.
The eclipses give $-1.2$.
If the ten values are added to the joint fit, no quantity moves by more than half its uncertainty, and the slowing of the decay (Section~\ref{sec:slowing}) has $2.6\sigma$ in place of $2.9\sigma$.
The velocities of the hot component are from Mg\,\textsc{ii}~4481~\AA\ and from Si\,\textsc{ii}~6347 and 6371~\AA\ in 39 spectra of 2018 to 2026.
Of all lines that we measured, these form in the hottest gas, and they move with the same amplitude as weaker lines of other metals.
The strengths of two TiO bands, near 6158 and 7054~\AA, were measured in 200 spectra from 2011 to 2026.
The fit uses the 142 that were taken more than 100~d from mid-eclipse.
The bands are weaker on the side of the giant that faces the hot component, so they trace the orientation of this side.

\section{The orbital decay}
\label{sec:decay}

\subsection{Eclipses over 120 years}
\label{sec:eclipses}

\begin{figure}[!t]
\centering
\includegraphics[width=\textwidth]{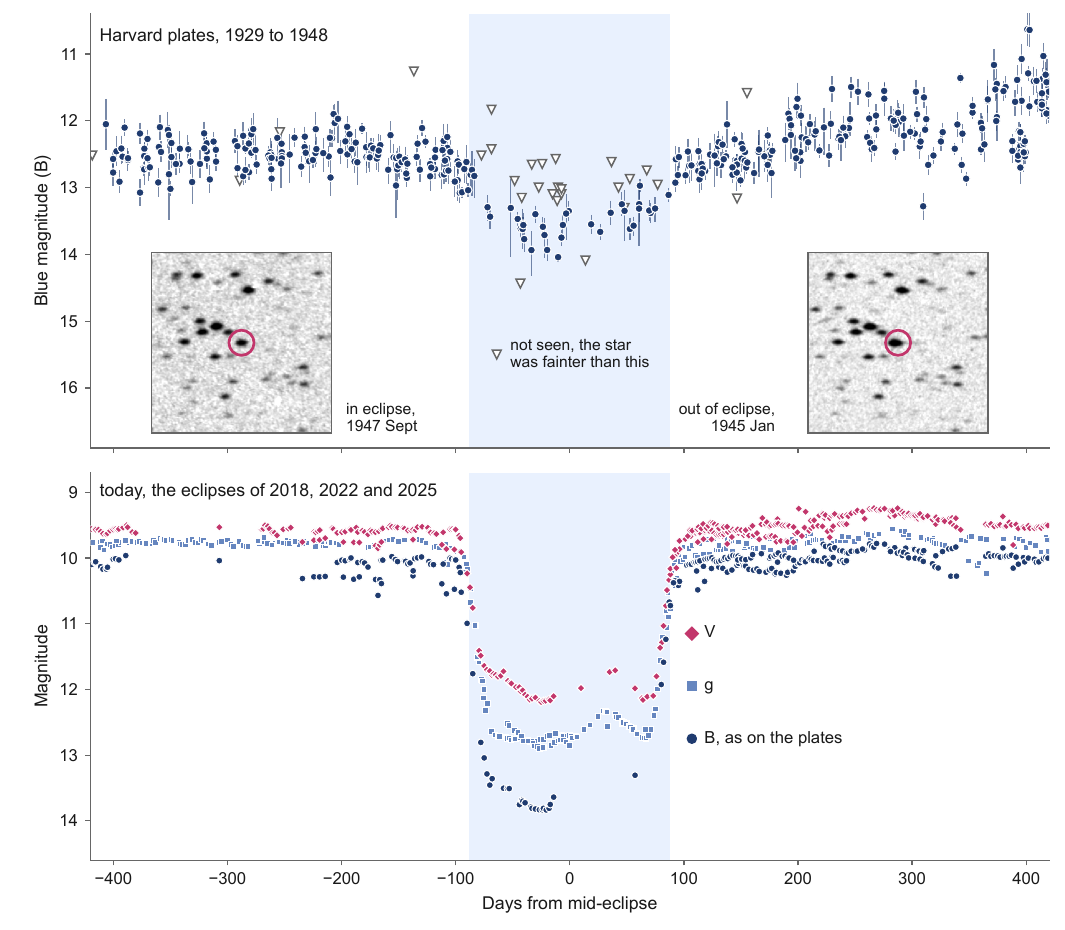}
\caption{The eclipse on photographic plates and in modern photometry. Top, blue magnitude on Harvard plates around the six eclipses of 1929 to 1947, of which that of 1936 is not used in the fit.
Triangles are upper limits, from DASCH or from our own measurement.
Insets, two plates of the same telescope, in eclipse and outside it, with BX~Mon in the circle.
Bottom, the eclipses of 2018, 2022 and 2025 in three bands.
The hot component is much brighter today, so the eclipses are deeper.
The shaded band is the duration of the eclipse.}
\label{fig:then}
\end{figure}

\begin{figure}[!t]
\centering
\includegraphics[width=\textwidth]{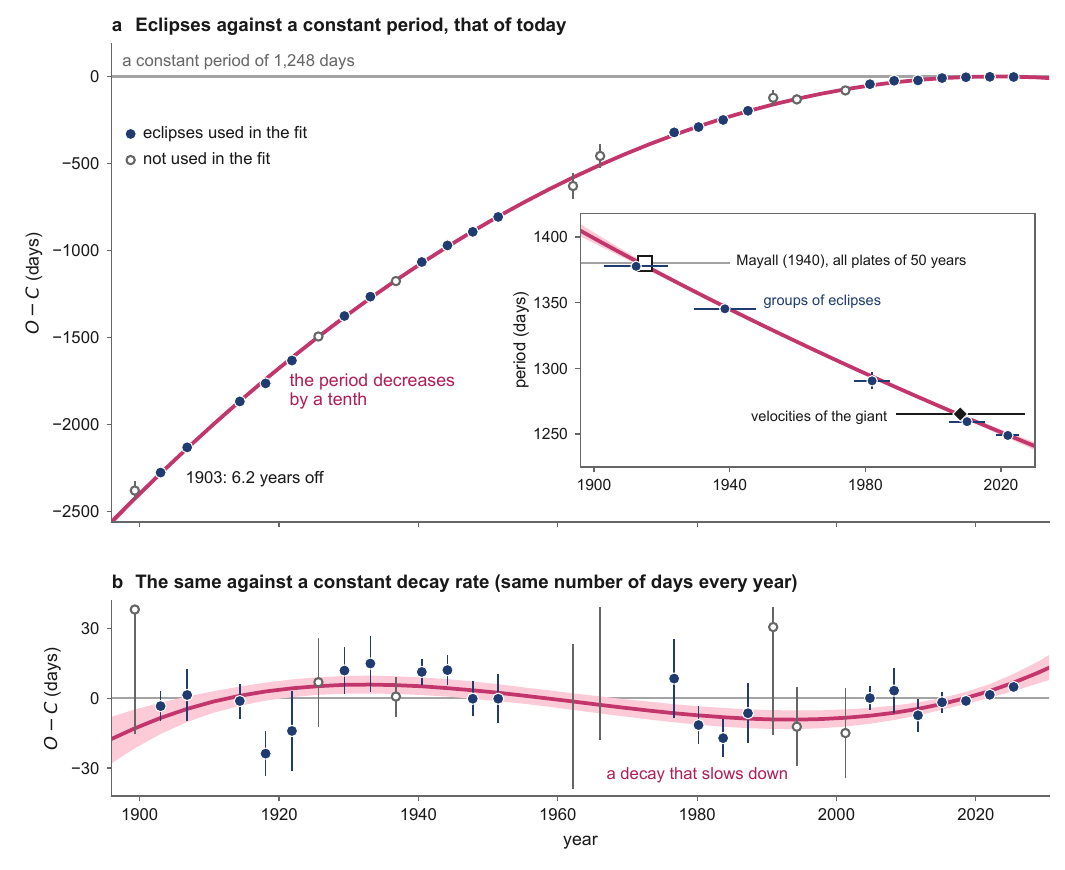}
\caption{Eclipse timing of BX~Mon from 1899 to 2025. (a) Observed minus calculated time of mid-eclipse ($O-C$) for a constant period of 1,248~d.
A constant period would give a straight line.
Filled points are the 22 eclipses used in the fit, open points the eight that are not used.
The curve is the joint fit to all data, with its 95\% range.
Inset, the orbital period: groups of three to five neighbouring eclipses, the radial velocities of the giant alone (diamond), and the period of \citet{Mayall1940} (square).
Horizontal bars give the years covered.
(b) The same for the best period with a constant decay rate.
The curve is the fit of panel (a), with its 68\% range, and shows the slowing as a wave.
Error bars are $1\sigma$ and are cut at the frame.
The eclipses of 1962 and 1966 lie outside it, so only their error bars are seen.}
\label{fig:clock}
\end{figure}

An eclipse of BX~Mon lasts 176~d (full width at half depth in flux) and is 3.7~mag deep in blue light ($B$) but 2.6 in $V$ today, as expected when a cool giant covers a hot component (Fig.~\ref{fig:then}).
Before 1954 the hot component was fainter and the eclipses were about 1~mag deep.
We measured the star on digitised Harvard plates \citep{Grindlay2012,Williams2025} blindly, with the dates hidden, and took the magnitudes of other plates from the Harvard catalogue.
Together with modern photometry this gives 22 eclipses between 1903 and 2025 with uncertainties of 1.6 to 17~d (Section~\ref{sec:times}, Fig.~\ref{fig:clock}, Table~\ref{tab:eclipses}).
Four of them fall between 1940 and 1972, a gap in the published light curve (\citealt{Leibowitz2011}; Appendix~\ref{app:number}).
Of the 38 nights until 1989 on which the star was as faint as the giant alone, 37 lie within 100~d of a mid-eclipse (Appendix~\ref{app:dips}).

Any constant period misses at least one of these eclipses by more than 300~d.
The orbital period $P$ was $1{,}392.0\pm1.7$~d in January 1905 and $1{,}248.2\pm1.2$~d in January 2023, a decrease of 10.3\% or a mean decay rate of $1.219\pm0.012$~d~yr$^{-1}$.
Mayall's period of 1,380~d agrees with the mean of the fit over the same years, $1{,}379\pm1$~d.
The 11 eclipses before 1952 give a decay rate of $1.25\pm0.11$~d~yr$^{-1}$ and the 11 after 1975 give $1.19\pm0.09$, and a constant period fails in each group ($\chi^2=130$ and 190 for 9~d.o.f.\ each), which rules out a switch between two fixed periods.
The radial velocities of the giant since 1988 alone give $1{,}265\pm2$~d but are too few to show the decay, and with ten more read from a published figure \citep{Brandi2009} they suggest a decay of $1.3\pm0.5$~d~yr$^{-1}$ (Section~\ref{sec:velocities}, Appendix~\ref{app:velocities}).
The folded plate photometry also shows the decay, without timing any eclipse (Fig.~\ref{fig:fold}, Appendix~\ref{app:light}).

\subsection{Evidence for slowing and its limits}
\label{sec:slowing}

A constant decay rate describes the 22 eclipses if each can be early or late with a scatter of about 5~d ($\chi^2/{\rm d.o.f.}=19.7/19$).
In the joint fit to all data (Section~\ref{sec:fit}) the decay rate $|\dot P|$ was $1.39\pm0.07$~d~yr$^{-1}$ around 1907 and is $1.06\pm0.05$ today, and a constant rate is disfavoured at $2.9\sigma$, or $2.4\sigma$ from the eclipse times alone.
Fits with free apsidal motion (a precession of the ellipse) and a free scatter (3 to 4~d in total) give 3.2 to $3.4\sigma$, so we find evidence at about $3\sigma$ that the decay is slowing.
With one more parameter, a constant rate with one period step of 6~d near 1940 describes the times slightly better than a slowing (see below).

In the joint fit the period $P$ changes as
\begin{equation}
\frac{{\rm d}P}{{\rm d}t}=\dot P_0\left(\frac{P}{P_0}\right)^{k-1},
\label{eq:clock}
\end{equation}
where $P_0$ and $\dot P_0$ are the period and its change at the eclipse of 2018.
The decay per orbit then scales as $P^{k}$, and a constant decay rate corresponds to $k=1$.
The significance of the slowing is the distance of $k=1$ from the median in units of the 68\% uncertainty on that side.

With this scatter of 5~d, the 22 times alone give $k=3.05$ and prefer a slowing decay by $\Delta\chi^2=5.6$ for one additional parameter, which is $2.4\sigma$.
The joint fit gives $k=3.54$ (2.67 to 4.40; ranges are 68\% unless stated) with about the same uncertainty, which is $2.9\sigma$.
The velocities cause this difference.
In fits in which the eccentricity falls with the period, $k$ is 3.5 with all data, 3.0 without the velocities of both stars and 3.2 without those of the giant or of the hot component, whereas leaving out the \textit{Gaia} positions or the TiO bands changes $k$ by less than 0.1.
The scatter is fixed at 5~d in the joint fit.
In two fits with free apsidal motion it is a free parameter, and the data give 3.0~d (2.0 to 4.5) with a broad prior around 4~d and 1.0~d (0.4 to 2.7) with a flat prior in its logarithm, or 4 and 3~d with the scatter of ingress and egress, and the significance of the slowing is then $3.2\sigma$ and $3.4\sigma$.
With 10~d of scatter it falls to $2.4\sigma$ in the joint fit and to $1.6\sigma$ in the times alone.
In fits to the times alone the slowing depends on the old eclipses.
It disappears without those of 1929 to 1951 ($k=0.2\pm1.5$) and without those of 1903 to 1921 ($k=1.1\pm2.4$), but remains if only 1903 and 1906 are left out ($k=4.3\pm1.2$).
A scatter that neighbouring eclipses share, with a correlation over four orbits, would lower the $2.9\sigma$ of the joint fit to $2.3\sigma$ if it is 5~d and to $2.0\sigma$ if it is 10~d.
A constant decay rate with one step of $6\pm2$~d in the period near 1940 describes the times better than a slowing ($\chi^2/{\rm d.o.f.}=10.2/17$ against 14.1/18, and 19.7/19 for a constant rate without a step).
The times alone do not fix the shape of the decay.
A polynomial of fifth degree, in which the decay rate rises from 0.6~d~yr$^{-1}$ in 1905 to 1.4 in 1950, falls to 1.0 in 1995 and rises again to 1.6 (1.2 to 2.0) in 2023, describes them about as well as the slowing ($\chi^2/{\rm d.o.f.}=11.3/16$), but its two additional parameters are not required ($\Delta\chi^2=2.8$, $p=0.25$).
Such a curve is poorly constrained at both ends of the data.
Mass transfer that removes a constant fraction of the period each year has $k=2$, and its decay rate becomes 10\% smaller from 1907 to 2023.
For the same transferred mass in every year it becomes 14 to 20\% smaller.

\subsection{Prediction of the next eclipses}
\label{sec:prediction}

The next mid-eclipse is predicted for 30~October 2028 (16~October to 12~November at 95\% confidence) and that of 2035 for 11~August (25~July to 29~August).

The date in 2028 is that of the third mid-eclipse after 2018 in the posterior samples.
The uncertainty of this date combines the 4.6~d of the fit with the scatter of 5~d for a single eclipse.
The period law that the standard formula of the tide (Section~\ref{sec:formulas}) predicts gives 26~October 2028, and the same decay in every orbit gives 15~October 2028.
If the decay had stopped in 2025, the eclipse of 2028 would come only about 2~d later, within its uncertainty, but that of 2035 would come 16~d later.
This is 1.8~times today's uncertainty of that date, which the eclipses of 2028 and 2032 will reduce.
As a test we predicted the last five eclipses from the earlier times alone with the tidal period law, whose radius and orbit come from all data.
The eclipses of 2011, 2015, 2018 and 2022 came 7.6, 0.8, 1.8 and 0.6~d early and that of 2025 came 0.4~d late, with uncertainties of 6 to 11~d.

\subsection{Other binaries with a decaying period}
\label{sec:binaries}

The decay timescale $P/|\dot P|$ is about 1,200~yr today.
The next shortest secure value for any binary star is about 4,400~yr, for an eclipsing binary in the LMC \citep{Glowacki2025}.
This leaves out binaries in the last years before they merge \citep{Tylenda2011,Karambelkar2026}, inner binaries disturbed by a close third star, and stars that orbit massive black holes \citep{Payne2021}.
Apart from these, BX~Mon has the fastest sustained decay known in any binary star.

Decay timescales $P/|\dot P|$ in the literature are about 4,400~yr for the eclipsing binary OGLE-LMC-ECL-17185 with a period of 8.9~d and 14~yr of data \citep{Glowacki2025}, 7,900 to 9,400~yr for the X-ray binary Circinus~X-1 \citep{Asai2014,Yu2024}, 255,000~yr for the eccentric binary MACHO~80.7443.1718 with a blue supergiant \citep{Kolaczek2022}, 0.5~Myr for the eccentric orbit of the pulsar PSR~J0045$-$7319 around a B~star, where tides are the likely cause \citep{Kaspi1996,Lai1996}, and 1.2~Myr for SX~Cas \citep{Erdem2014}, a binary with a cool giant on a circular orbit \citep{Andersen1989}.
An earlier value of 1,750~yr for Circinus~X-1 \citep{Clarkson2004} did not predict its later flares.
Values of 1,310 and 1,950~yr were once suggested for the symbiotic stars V1329~Cyg \citep{Chochol2001} and AG~Dra \citep{VanHamme2002}, but later data of the first follow a constant period \citep{Arkhipova2015}, and the authors of the second consider theirs unlikely to be real.

\subsection{Other symbiotic stars}
\label{sec:others}

\begin{figure}[!t]
\centering
\includegraphics[width=\textwidth]{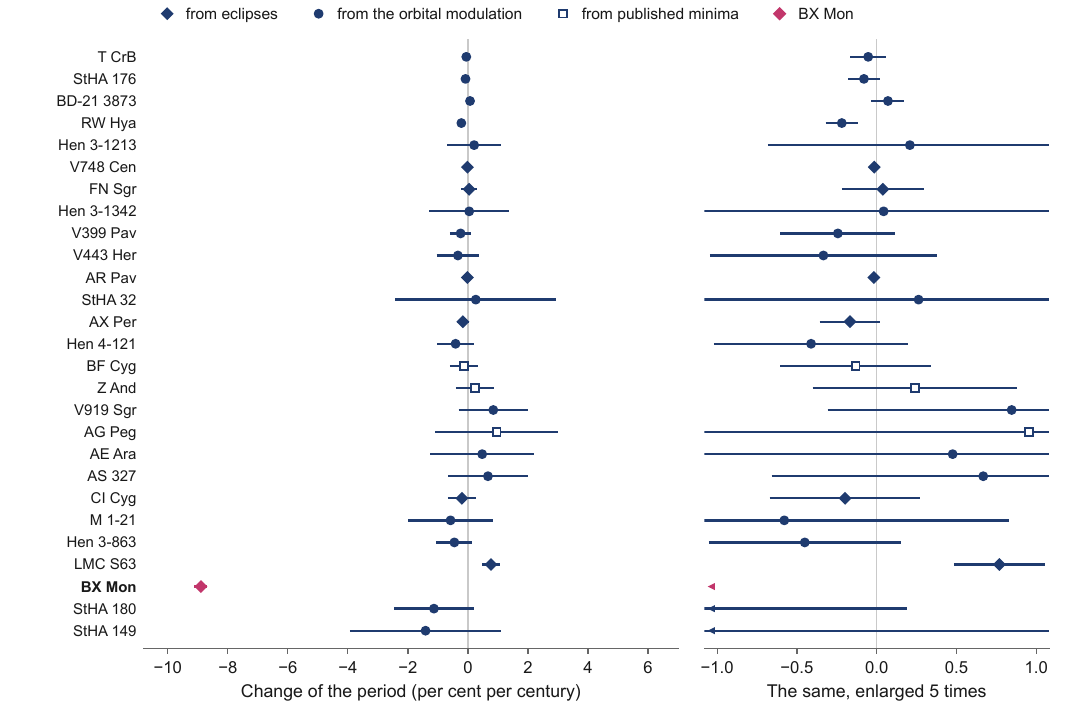}
\caption{BX~Mon among other symbiotic stars. Change of the orbital period in \% per century for BX~Mon and 26 other symbiotic stars, with $1\sigma$ uncertainties, from one model of their light curves (circles), from their eclipses (diamonds) or from published times of minimum (squares).
The right panel enlarges the scale five times, and arrows mark stars outside it.}
\label{fig:others}
\end{figure}

None of the 26 other symbiotic stars we followed over the same century changes its period by more than 2.7 times its uncertainty (Fig.~\ref{fig:others}).

From the 144 symbiotic stars that we measured on Harvard plates we took all that have at least 200 good measurements, at least 10 orbits between the first and the last plate, and a variation of the blue flux with the orbit.
The sample has 33 stars.
One model of the light curve, with a period that may change, was fitted to plates and modern data of each star and of BX~Mon.
A period can be followed in 26 of them, with an uncertainty below 4\% per century, in three only from published times of minimum.
The uncertainty is the largest of the fit uncertainty, the scatter after leaving out one tenth of the record at a time, and the scatter in simulated light curves.
For the stars with single eclipses or published times of minimum it comes from fits to redrawn times.
A decay like that of BX~Mon is excluded in each of them, at about $3\sigma$ or more, so the long record alone does not explain why we find it in BX~Mon.
The most significant change is that of LMC~S63, whose period grows by 2.7 times its uncertainty.

\section{The orbit and the radius of the giant}
\label{sec:orbit}

\begin{figure}[!t]
\centering
\includegraphics[width=\textwidth]{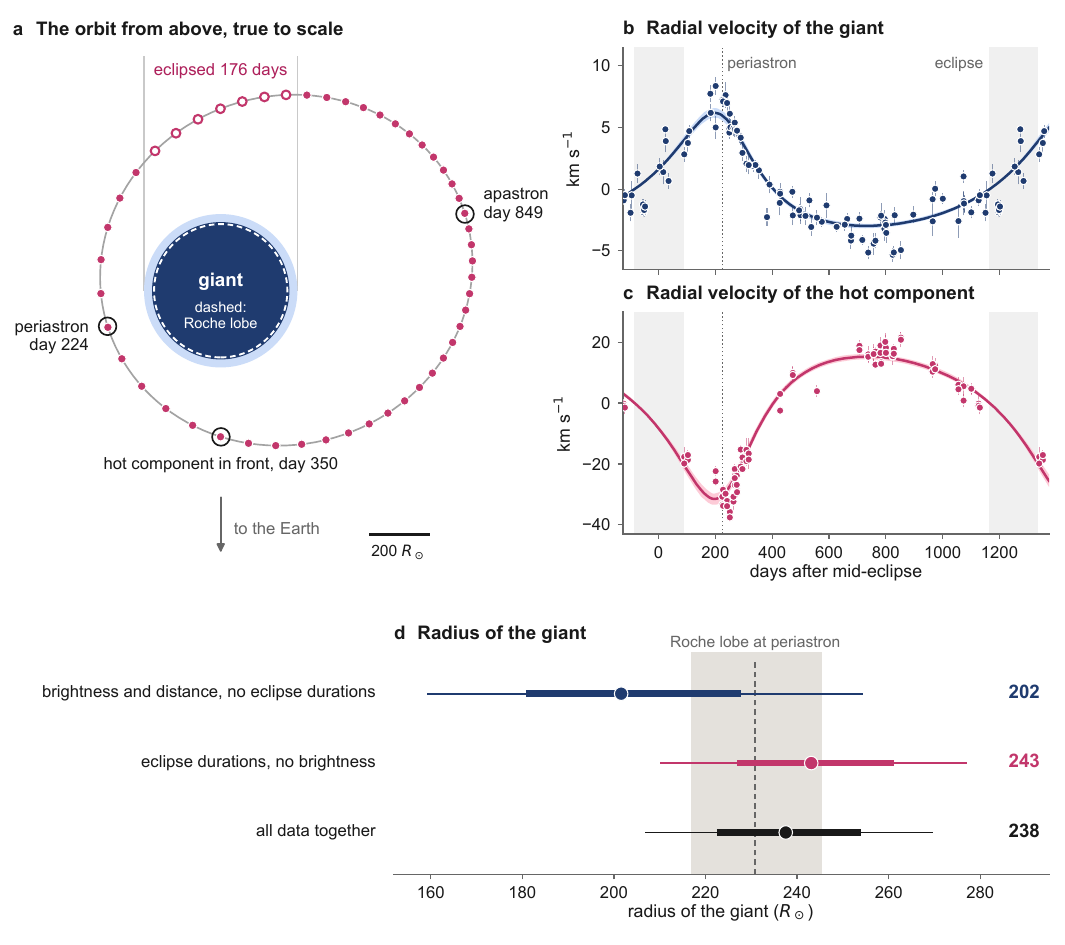}
\caption{The orbit and the radius of the giant. (a) The orbit seen from above, to scale, with the hot component every 25~d.
The giant is at one focus of the ellipse.
At the open points the hot component is eclipsed.
The pale ring is the extended atmosphere of the giant, which also absorbs the flux of the hot component, and the dashed circle is the Roche lobe at periastron.
Days are counted from mid-eclipse.
(b, c) Radial velocities of the giant and of the hot component, with the fit and its 68\% range.
Grey bands are the eclipses, and points near the ends are drawn twice.
(d) Radius of the giant from the fit without the eclipse durations, from the fit without the brightness of the giant, and from all data.
The dashed line and the grey band are the Roche lobe at periastron with its 68\% range.
Thick and thin bars are the 68 and 95\% ranges.}
\label{fig:orbit}
\end{figure}

The tide depends sharply on the radius $R$ of the giant and on the distance at closest approach (periastron).
We therefore fitted one orbit to all data: the eclipses, the radial velocities of both components, the TiO bands of the giant, astrometry from the \textit{Gaia} satellite \citep{Gaia2026}, and the near-infrared brightness of the giant (Fig.~\ref{fig:orbit}, Table~\ref{tab:orbit}).

\subsection{Joint fit to all data}
\label{sec:fit}

The orbit is a Keplerian ellipse with a constant eccentricity and direction and a period that changes as in equation~(\ref{eq:clock}).
An eclipse begins and ends when the projected distance of the stars crosses the radius that hides half of the flux of the hot component.
We take it as 1.005 times the radius of the giant with its outer atmosphere.
We measured the thickness of this atmosphere from 14 spectra taken while the hot component came out of the eclipse of 2022, and we required the lowest layers, which the spectra do not reach, to be at least as dense as in an atmosphere at rest.
The fit gives a thickness of 11.0 (9.1 to 13.2)\% of the radius.
We adopted an intrinsic timing scatter of 5~d for each eclipse, which gives a constant decay rate a $\chi^2/{\rm d.o.f.}$ of about 1, although fits with free apsidal motion need only 1 to 3~d besides that of ingress and egress (Section~\ref{sec:slowing}).
Ingress and egress have an additional free scatter, 3.3 (2.4 to 4.8)~d in the fit, so the total scatter of mid-eclipse is 5.5~d.
The constant eccentricity is a simplification.
If it fell from 0.41 to 0.37, the eclipses would move by about 0.6~d per orbit against those of the fit, evenly to within 0.4~d, which does not matter for the slowing.
The remaining velocity noise of each star and the noise of the bands are correlated in time, with free amplitudes and correlation times.
The eclipses may be shifted as a whole against the orbit by $0\pm5$~d, for an uneven atmosphere of the giant, and the irradiated side may shift the lines of the giant by a free fraction, between 0 and 1, of the computed effect.
The \textit{Gaia} positions are fitted for each of 80 transits with terms for the difference between its two fields of view and for colour.

The priors are flat for $\sqrt{e}\cos\varpi$ and $\sqrt{e}\sin\varpi$, which is flat in the eccentricity $e$ and in the direction $\varpi$ of the ellipse, and for the velocity semi-amplitudes $K_1$ and $K_2$, $P_0$, $\dot P_0$, the logarithm of the eclipse radius and the cosine of the inclination (between $-0.6$ and 0.6), and flat in $k$ from $-6$ to 12.
The zero point of the parallax is $-0.066\pm0.030$~mas.
The giant has $49.3\pm3.8$ solar radii ($R_\odot$) per kiloparsec of distance, from its near-infrared brightness ($K=5.71$) and a relation measured on giants, with the scatter of nine symbiotic giants that were resolved by interferometry \citep{Merc2025a,Boffin2025} as the uncertainty.
The effective temperature $T_{\rm eff}=3{,}390\pm60$~K follows from the radius and brightness and agrees with that of the spectral type \citep{VanBelle2021}, $3{,}381\pm69$~K. The Roche lobe at periastron, within which material is bound to the giant, is computed as the radius of equal volume for the measured rotation.
Published and our own line widths give a projected rotational velocity $v\sin i$ of about 7 to 11~km~s$^{-1}$ \citep{Zamanov2007,Dumm1998}.
We take it as a uniform range of 0.67 to 1.1 rotations per orbit, which is 6.5 to 10.6~km~s$^{-1}$ for a radius of 238~$R_\odot$.

We sampled the 41 free parameters together with our own Hamiltonian Monte Carlo code, written in Python with JAX, in two independent runs with different random seeds and 5,000 posterior samples.
The convergence statistic $\hat R$ is 1.004.
We quote medians with 68\% ranges.
A simpler form of the model, with the scatter of single eclipses free, recovered the orbit of about 120 simulated data sets, but its radii came out too large by $0.009\,a$ on average, where $a$ is the semi-major axis.
If the same bias holds here, the radius falls by 6~$R_\odot$ and the predicted tides by 18 to 21\%.
We do not correct for it.
Table~\ref{tab:checks} gives the result for other choices.

\begin{table}[t]\centering\small\setlength{\tabcolsep}{4pt}\caption{Orbit, masses and radius from the joint fit. Medians with the 68 and 95\% ranges. The semi-major axis and the Roche lobe are those of 2018.}\label{tab:orbit}
\begin{tabular}{llrrr}\toprule Quantity & Unit & Median & 68\% & 95\%\\\midrule
Orbital period $P$, January 1905 & d & 1392.0 & 1390.4 to 1393.8 & 1388.9 to 1395.6 \\
Orbital period $P$, January 2023 & d & 1248.2 & 1247.1 to 1249.4 & 1245.9 to 1250.5 \\
Decay rate $|\dot P|$, about 1907 & d~yr$^{-1}$ & 1.39 & 1.32 to 1.47 & 1.27 to 1.55 \\
Decay rate $|\dot P|$, January 2023 & d~yr$^{-1}$ & 1.06 & 1.02 to 1.11 & 0.97 to 1.16 \\
Mean decay rate $|\dot P|$, 1905 to 2023 & d~yr$^{-1}$ & 1.219 & 1.207 to 1.231 & 1.196 to 1.243 \\
Eccentricity $e$ &  & 0.367 & 0.350 to 0.385 & 0.333 to 0.403 \\
Inclination $i$ & deg & 87.8 & 85.3 to 89.3 & 81.9 to 89.9 \\
Mass of the giant $m_1$ & $M_\odot$ & 1.96 & 1.68 to 2.23 & 1.44 to 2.57 \\
Mass of the hot component $m_2$ & $M_\odot$ & 0.385 & 0.336 to 0.428 & 0.292 to 0.490 \\
Semi-major axis $a$ & $R_\odot$ & 649 & 619 to 677 & 589 to 707 \\
Periastron, after mid-eclipse & d & 224 & 209 to 240 & 194 to 252 \\
Radius of the giant $R$ & $R_\odot$ & 238 & 223 to 254 & 207 to 269 \\
$R/a$ &  & 0.367 & 0.353 to 0.381 & 0.339 to 0.395 \\
Roche lobe at periastron & $R_\odot$ & 231 & 217 to 245 & 203 to 259 \\
Radial velocity semi-amplitude of the giant $K_1$ & km s$^{-1}$ & 4.62 & 4.32 to 4.90 & 4.02 to 5.16 \\
Radial velocity semi-amplitude of the hot component $K_2$ & km s$^{-1}$ & 23.5 & 22.3 to 24.7 & 21.0 to 26.0 \\
Distance & kpc & 4.52 & 4.19 to 4.90 & 3.89 to 5.23 \\
\bottomrule\end{tabular}\end{table}

\begin{table}[t]\centering\footnotesize\setlength{\tabcolsep}{4pt}\caption{The joint fit with other assumptions. Medians of the joint fit, of four fits with other assumptions, and of the same fit with other weights (last column). The assumptions are the scatter of a single eclipse (10 or 2.5~d in place of 5), the \textit{Gaia} noise without the terms for the two fields of view and for colour, another form of the \textit{Gaia} noise, and weights that favour a denser atmosphere of the giant, with lowest layers up to three times as dense as at rest.}\label{tab:checks}
\begin{tabular}{lrrrrrr}\toprule Quantity & Joint fit & 10~d & 2.5~d & No field term & Other noise & Denser atmosphere\\\midrule
Eccentricity $e$ & 0.367 & 0.369 & 0.366 & 0.365 & 0.371 & 0.366 \\
Inclination $i$ (deg) & 87.8 & 87.6 & 87.7 & 84.3 & 86.9 & 87.8 \\
Mass of the giant $m_1$ ($M_\odot$) & 1.96 & 1.95 & 1.96 & 2.03 & 1.99 & 1.93 \\
Mass of the hot component $m_2$ ($M_\odot$) & 0.385 & 0.385 & 0.384 & 0.404 & 0.391 & 0.380 \\
Radius of the giant $R$ ($R_\odot$) & 238 & 238 & 237 & 248 & 239 & 234 \\
$R/a$ & 0.367 & 0.367 & 0.366 & 0.378 & 0.366 & 0.363 \\
Roche lobe at periastron ($R_\odot$) & 231 & 230 & 232 & 234 & 231 & 230 \\
Period $P$, January 1905 (d) & 1392.0 & 1392.2 & 1391.9 & 1391.9 & 1392.1 & 1392.0 \\
Period $P$, January 2023 (d) & 1248.2 & 1248.9 & 1248.0 & 1248.2 & 1248.2 & 1248.3 \\
Decay rate $|\dot P|$, about 1907 (d~yr$^{-1}$) & 1.39 & 1.41 & 1.39 & 1.39 & 1.39 & 1.39 \\
Decay rate $|\dot P|$, January 2023 (d~yr$^{-1}$) & 1.062 & 1.044 & 1.070 & 1.065 & 1.063 & 1.062 \\
Exponent $k$ & 3.54 & 3.83 & 3.42 & 3.48 & 3.55 & 3.54 \\
\bottomrule\end{tabular}\end{table}

\subsection{Orbit, masses and radius}
\label{sec:radius}

The orbit is nearly edge-on, with an eccentricity $e$ of 0.367 (0.350 to 0.385), and the masses of the giant and of the hot component are 1.96 (1.68 to 2.23) and 0.385 (0.336 to 0.428) solar masses ($M_\odot$).

The radius of the giant is 238 (223 to 254)~$R_\odot$.
At periastron the stars are 410 (388 to 434)~$R_\odot$ apart, and the Roche lobe has a radius of 231 (217 to 245)~$R_\odot$, so the two radii are equal within the uncertainties.

Without the brightness, the eclipse durations give $R=243$ (227 to 261)~$R_\odot$, and the brightness without the durations gives 202 (181 to 228)~$R_\odot$.
The apsidal motion gives a third estimate: the tidal bulge should cause 0.8$^\circ$ to 1.1$^\circ$ per orbit for a model giant of 238~$R_\odot$, and about half as much for one of 202.
The durations of the eclipses before 1952 show no apsidal motion, at most 0.6$^\circ$ per orbit at 95\% confidence, or 0.8$^\circ$ with photometry that was not blind (Section~\ref{sec:apsidal}).
This suggests, at about 2 to $3\sigma$, that the giant is smaller than 238~$R_\odot$, is more centrally condensed or was larger around 1940.

\subsection{Comparison with earlier values}
\label{sec:earlier}

Earlier orbits of BX~Mon had eccentricities of 0.42 to 0.49, and the giant was given $3.7\pm1.9$~$M_\odot$ and $160\pm50$~$R_\odot$ \citep{Dumm1998,Fekel2000,Brandi2009}.
They rested on fewer radial velocities of the giant, on few or no velocities of the hot component and on a constant period.
Our mass agrees with the earlier one within its uncertainty, and our radius is larger by 1.6 times the earlier uncertainty.
Our parallax is 0.221 (0.204 to 0.239)~mas, a distance of 4.5~kpc, whereas about 3~kpc is often quoted.
The orbit moves the giant on the sky by about 0.11~mas, half of the parallax, with a period close to 3.4~yr, so we fit the parallax together with the orbit.

\subsection{Apsidal motion}
\label{sec:apsidal}

The bulge of the giant and its rotation should cause a forward apsidal motion \citep{Sterne1939} of
\begin{equation}
\Delta\varpi=360^\circ\,k_2\left(\frac{R}{a}\right)^5\left[15\,\frac{m_2}{m_1}\,\frac{1+\frac{3}{2}e^2+\frac{1}{8}e^4}{(1-e^2)^5}+\left(1+\frac{m_2}{m_1}\right)\frac{s^2}{(1-e^2)^2}\right]
\label{eq:turn}
\end{equation}
per orbit, where $e$ is the eccentricity, $m_1$ and $m_2$ the masses of the giant and the hot component, $s$ the rotations of the giant per orbit, and $k_2$ the apsidal constant, which is small if the mass is centrally concentrated.
A star of 2~$M_\odot$, computed with the stellar evolution code MESA \citep{Paxton2011,Jermyn2023} and the settings of \citet{Esseldeurs2024}, has $k_2=0.037$ to 0.044 at 170 to 242~$R_\odot$.
This means 0.75$^\circ$ to 0.91$^\circ$ per orbit (0.62 to 1.09 with the uncertainties of the orbit and radius) for our radius, and 0.38 to 0.46 (0.23 to 0.74) for the radius from the brightness.
Our own model giants have $k_2=0.040$ to 0.052.
Equation~(\ref{eq:turn}) holds for a slow tide of small amplitude.
The higher orders of the tide and its frequency, which is about half of that of the slowest oscillation of the giant, raise this rate, so we compare with 0.8 (the formula) to about 1.1$^\circ$ per orbit (with these effects).

We repeated the fit with a free apsidal rate, an eccentricity that keeps the periastron distance constant, and the full light curves of the eleven old eclipses in place of their times.
The apsidal motion is 0.08$^\circ$ per orbit ($-0.37$ to 0.48 at 95\%) if the hot component varies freely and 0.22 ($-0.14$ to 0.55) if its flux also follows the orbit.
With the non-blind photometry it is 0.20 ($-0.32$ to 0.72) and 0.36 ($-0.08$ to 0.79).
Apsidal motion as fast as in the models would have made the eclipses around 1940 about 20~d shorter than today, and they were not.
In this fit the durations of the old eclipses follow from the orbit and are not limited to 165 to 190~d.
We compared the apsidal motion with the prediction for the radius and orbit of each posterior sample.
The four versions of the fit fall short of the formula by $1.8\sigma$ to more than $3\sigma$, and by at least $2.8\sigma$ if the prediction is raised for the higher orders and the frequency of the tide.

The limit depends on the durations of the old eclipses, and it assumes that the giant was as large then as today.
A giant that was 12\% larger in 1940 would hide an apsidal motion of 0.8$^\circ$ per orbit.
Without these durations the other data prefer a fast apsidal motion of 2.7 (0.7 to 4.9 at 95\%), partly because the eclipse of 2025 lasted about 9~d longer than that of 2022, which can be scatter.
A fit in which the apsidal motion follows from the radius of the giant is described in Appendix~\ref{app:turn}.
When the apsidal motion is left free, no quantity of the orbit or of the period moves by more than half its uncertainty with the blind photometry.
With the non-blind photometry the orbit and the radius stay the same, and the slowing becomes stronger ($k=4.2$).

\subsection{Pulsation of the giant}
\label{sec:pulsation}

In pulsation models \citep{Trabucchi2021} the fundamental mode of a giant of 1.96~$M_\odot$ has a period of about 200~d for 238~$R_\odot$ and about 150~d for 202~$R_\odot$, but it dominates the pulsation only above about 265~$R_\odot$.
After the orbit is removed, the velocities of the giant show no significant signal between 120 and 240~d, and the amplitude there is at most 0.9~km~s$^{-1}$ (95\% confidence).
There may be a signal at 88~d ($0.9\pm0.2$~km~s$^{-1}$), but noise alone gives one this strong between 60 and 300~d in about 1\% of the cases.
The mode of this signal is not known, so we do not use it to estimate the radius.
Pulsation within these limits changes the radius by less than 3\%, which moves ingress and egress by less than 3~d, within their scatter in the fit (3.3~d).

\section{Mass transfer and other causes}
\label{sec:causes}

\begin{figure}[!t]
\centering
\includegraphics[width=\textwidth]{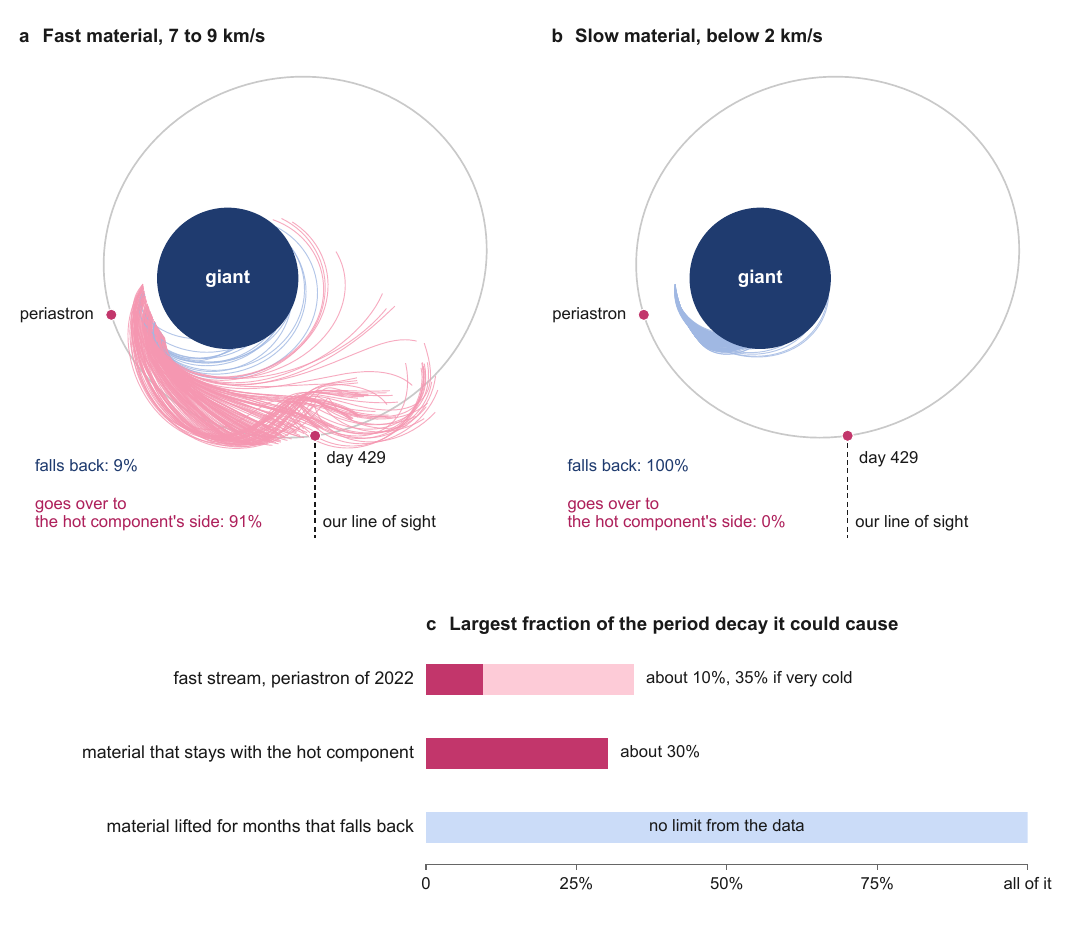}
\caption{Material that leaves the giant at periastron. (a, b) Trajectories of 160 test particles released towards the hot component at 7 to 9 and at 0.5 to 2~km~s$^{-1}$, seen from above.
All particles start from one point and without thermal motion, which widens a real stream.
Blue trajectories fall back on the giant within 330~d, and pink ones do not.
The dashed line is our line of sight to the hot component on day 429 after mid-eclipse.
(c) Largest fraction of the observed period decay that each kind of material could cause (above it, 95 of 100 computed streams or trajectories are excluded).}
\label{fig:gas}
\end{figure}

Mass transfer from the heavier giant to the lighter hot component shrinks the orbit.
If the material is released at periastron, the observed decay rate requires about $6\times10^{-5}$~$M_\odot$~yr$^{-1}$.
Accreted by a white dwarf, this would release a luminosity of about 40,000 solar luminosities ($L_\odot$), which is not observed.
A stream towards the hot component would stand in front of it for months and leave strong absorption lines in its spectrum.
Spectra from spring 2023 do not show them, so at the periastron of 2022 such a stream caused at most about a tenth of the decay, or a third if it was very cold (1,500~K, Fig.~\ref{fig:gas}).
Clouds of material that stay with the hot component can account for at most about 30\% of the decay on 95 of 100 computed trajectories.

Mass loss from the binary would also have to reach about $6\times10^{-5}$~$M_\odot$~yr$^{-1}$, and the dust that forms in such an outflow is not observed.
To explain the decay, a third star would have to change the velocity of the binary by a tenth of the speed of light, and a magnetic cycle would have to rearrange almost the whole giant (Appendix~\ref{app:causes}).
Of the mechanisms that we tested, only the tide on the giant (Section~\ref{sec:tide}), including lifted material that falls back, can explain most of the decay.

\subsection{Limits on mass transfer}
\label{sec:transfer}

If all transferred mass stayed with the hot component and the orbit were circular, the whole decay would need $1.4\times10^{-4}$~$M_\odot$~yr$^{-1}$.
If the material is released at periastron of the measured orbit, the need is smaller by the factor $(1+e)/(1-e)=2.2$, which gives $6.2\times10^{-5}$~$M_\odot$~yr$^{-1}$ \citep{Sepinsky2007}.
Accreted by a white dwarf of 0.018~$R_\odot$, this material would release about 42,000~$L_\odot$, whereas the hot component has 1,000 to 5,000.
Material that only passes to the surroundings of the hot component releases less.
Test particles were released from the giant around periastron with speeds of 0.5 to 12~km~s$^{-1}$ and followed in the gravity of both stars.
For each trajectory we computed the effect on the orbit, the column density in front of the hot component and of the giant on the dates of our spectra, and the light curve.
The limit on a stream comes from the spectra of spring 2023, each of which limits the covered part of the hot component at 95\% confidence.
In a separate calculation, a smooth stream of 4.5 to 14~km~s$^{-1}$ that causes the whole decay would place a hydrogen column density of at least $10^{25}$~cm$^{-2}$ in front of the hot component and would show strong lines of ionised titanium, which are absent.
On our orbit 95 of 100 such streams are excluded if they carry more than 0.10 of the needed mass at an inclination of 87.5$^\circ$, or 0.12 at 85$^\circ$.
For the coldest material (1,500~K) these limits are 0.35 and 0.45.
The spectra after the periastron of January 2026 miss the months from May to September, in which a stream would stand in front of the hot component, so they set no limit.
For material that stays with the hot component we compared 3,330 trajectories of clouds from 555 stars, drawn from the fit, with the spectra and the light curve, each for every possible fraction of the decay.
A fraction is excluded if $\Delta\chi^2$ exceeds 9, which is $3\sigma$ for one parameter.
Fractions above 0.3 are excluded on 95 of 100 trajectories, and above one half on 99 of 100.
For clouds faster than 7~km~s$^{-1}$ the limit is weaker, about one half.
Of all trajectories, 17 (at 4 to 12~km~s$^{-1}$) are allowed for any fraction, because hardly any of their material is in front of the hot component on a day with data.
Material that falls back leaves no such mark, and our data set no limit on it.
We count it as a part of the tide.

\subsection{Limits on mass loss}
\label{sec:loss}

Material that leaves the binary through the outer Lagrange point, 1.27 semi-major axes from the centre of mass, carries away angular momentum and would have to amount to about $5.6\times10^{-5}$~$M_\odot$~yr$^{-1}$.
The infrared colour $K-[22]=1.10$~mag of BX~Mon (2MASS and AllWISE) corresponds to about $1.4\times10^{-7}$~$M_\odot$~yr$^{-1}$ in the winds of such giants, and this colour traces the mass loss to within a factor of ten \citep{McDonald2018}, so we allow at most $2\times10^{-6}$ in a flow that forms dust.
This limit has no formal confidence level.
Radio maps at 3~GHz \citep{Lacy2020} show nothing above 0.23~mJy ($3\sigma$), which limits an ionised flow of 20~km~s$^{-1}$ to $4\times10^{-7}$~$M_\odot$~yr$^{-1}$.

\section{The tide}
\label{sec:tide}

\begin{figure}[!t]
\centering
\includegraphics[width=\textwidth]{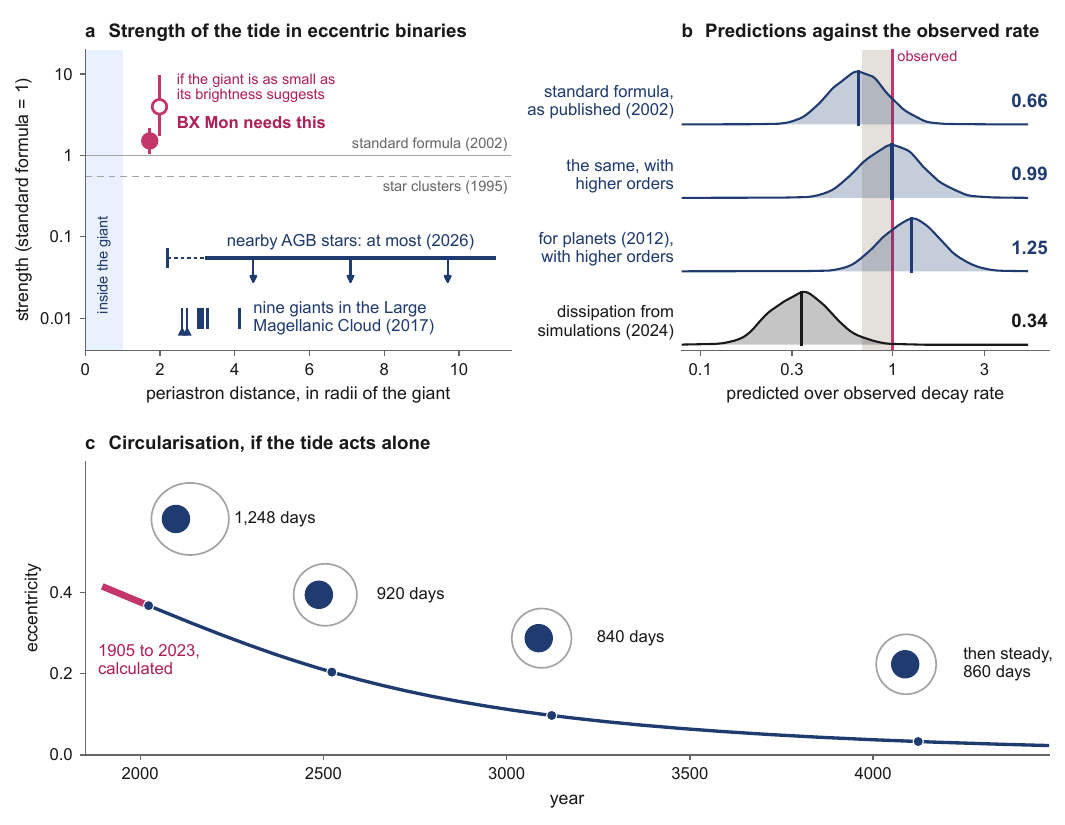}
\caption{The strength of the tide and the circularisation of the orbit. (a) Strength of the tide in eccentric binaries with a giant, in units of the standard formula as published \citep{Hurley2002}, against the periastron distance in radii of the giant.
Filled red point, BX~Mon with the radius from all data; open red point, with the radius from its brightness (bars, 68\%).
Short lines, nine giants in the LMC \citep{Nie2017}, whose orbits are described by a strength of 0.01 if they began with an eccentricity of 0.99; triangles, two that fill 0.9 of their Roche lobes.
Thick blue line, upper limit from the descendants of nearby AGB stars \citep{Decin2026}, at the distances of these stars today; its thin dashed part reaches to the closest of them.
Grey dashed line, calibration from star clusters \citep{Verbunt1995}.
(b) Predicted over observed decay rate today for the standard formula as published and with all orders, and for the formula used for planets \citep{Mustill2012} and dissipation from simulations \citep{Esseldeurs2024}, both with all orders and without oscillations.
Curves are probability distributions, dark lines and numbers their medians.
In the shaded band, material that stays with the hot component could supply the rest.
(c) Eccentricity expected if the tide acts alone, with its strength set by the observed rate.
The thick part covers 1905 to 2023, when the period was measured and the eccentricity is calculated.
Points mark the years of the small orbits, which are to scale with the giant and labelled with their periods (for the small rise of the period at the end see Section~\ref{sec:integration}).}
\label{fig:tide}
\end{figure}

In the standard theory, dissipation in the envelope makes the tidal bulge lag behind the companion, and this lag removes energy from the orbit \citep{Hut1981,Hurley2002}.
For the measured orbit, masses, radius and rotation, without free parameters, the standard formula gives 0.66 times the observed decay rate (Fig.~\ref{fig:tide}b, Table~\ref{tab:tides}).
With tidal orders above the lowest one (quadrupole), which matter in a binary this close, it gives 0.99.
The tide weakens as the orbit circularises, and the predicted decay rate becomes 18\% smaller from 1907 to 2023, and we observe 24 (16 to 31)\%.
Steady mass transfer would give 10 to 20\% and is also consistent with the slowing.

Turbulent dissipation taken from simulations and integrated through the whole envelope \citep{Duguid2020,Esseldeurs2024} gives, with the higher orders, 0.34 times the observed rate.
With the 202~$R_\odot$ from the brightness, the standard formula gives 0.3 and the dissipation from simulations 0.1 times the observed rate, both with higher orders (Table~\ref{tab:tides}).

\begin{table}[t]\centering\small\setlength{\tabcolsep}{4pt}\caption{Predicted over observed decay rate for the versions of the tide. Medians and 68\% ranges for the radius of the giant from all data and for the one from its brightness. The higher orders are those above the quadrupole. The last row uses model giants of a preliminary fit.}\label{tab:tides}
\begin{tabular}{lrr}\toprule Version of the tide & 238~$R_\odot$ & 202~$R_\odot$\\\midrule
Standard formula, as published \citep{Hurley2002} & 0.66 (0.48 to 0.93) & 0.25 (0.11 to 0.55)\\
Standard formula with higher orders & 0.99 (0.69 to 1.43) & 0.34 (0.13 to 0.79)\\
Formula for planets \citep{Mustill2012} & 0.88 (0.63 to 1.21) & 0.33 (0.14 to 0.72)\\
Formula for planets with higher orders & 1.25 (0.88 to 1.77) & 0.42 (0.17 to 0.99)\\
Dissipation from simulations \citep{Esseldeurs2024} with higher orders & 0.34 (0.23 to 0.48) & 0.10 (0.04 to 0.26)\\
The same with tidally excited oscillations & 3.1 (0.8 to 6.3) & 0.19 (0.04 to 1.68)\\\bottomrule\end{tabular}\end{table}

\begin{figure}[!t]
\centering
\includegraphics[width=.94\textwidth]{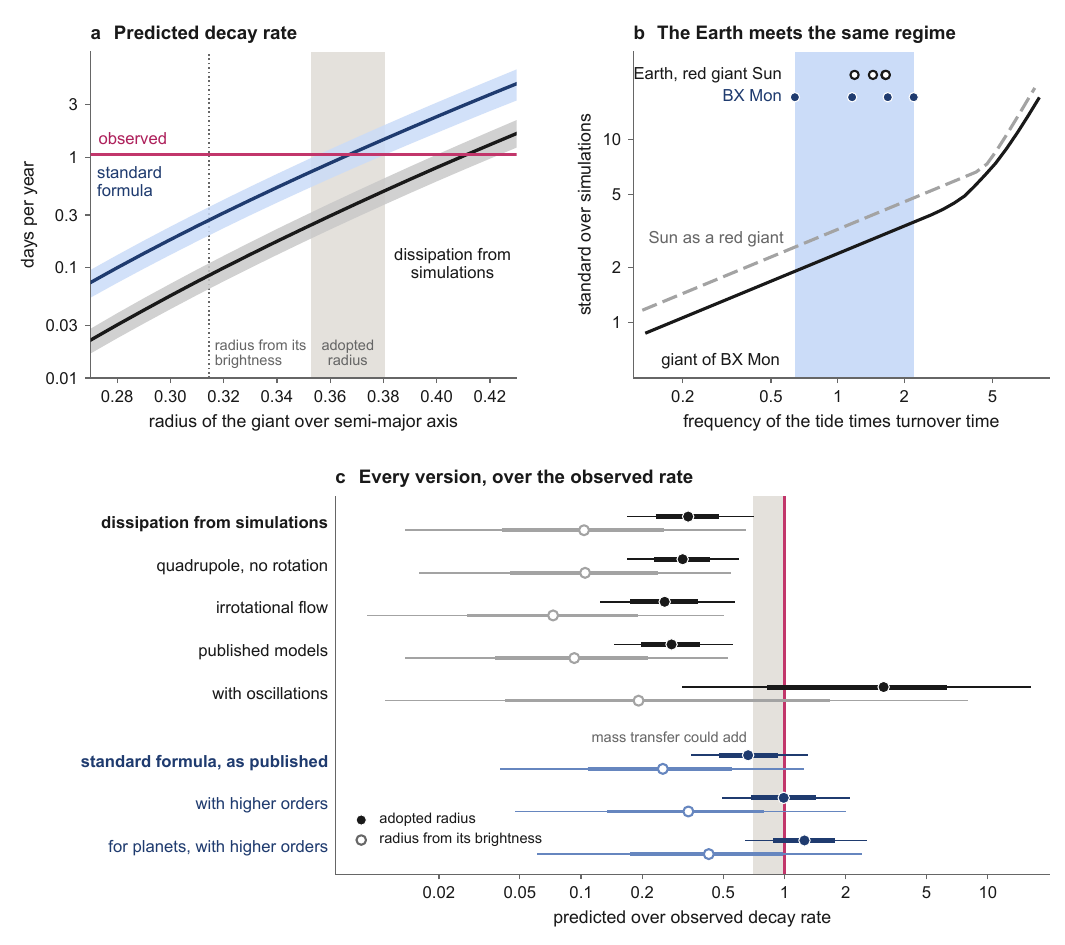}
\caption{All versions of the tide. (a) Predicted decay rate against the radius of the giant over the semi-major axis for the standard formula \citep{Hurley2002} and for dissipation from simulations \citep{Esseldeurs2024}, both with all orders of the tide, with 68\% ranges.
The dotted line is the radius from the brightness of the giant.
(b) Ratio of the two against the angular frequency of the tide times the convective turnover time, for the giant of BX~Mon and for the Sun as a giant.
Filled points are the four harmonics of the orbit that cause most of the predicted decay of BX~Mon, the band is their range, and open points are the Earth at four stages of the Sun as a red giant (two of them nearly coincide).
(c) Predicted over observed decay rate for each version.
The shaded band is as in Fig.~\ref{fig:tide}b.
``Quadrupole, no rotation'' leaves out the higher orders and the rotation of the giant, ``irrotational flow'' means that the material in the bulge moves without vorticity, and ``published models'' are the giants of \citet{Esseldeurs2024}.
Filled points use the radius from all data, open points the radius from the brightness.
Thick and thin bars are the 68 and 95\% ranges.
The row with oscillations uses model giants of a preliminary fit, which differ from the final values by less than half the uncertainty.}
\label{fig:tides}
\end{figure}

\begin{figure}[!t]
\centering
\includegraphics[width=\textwidth]{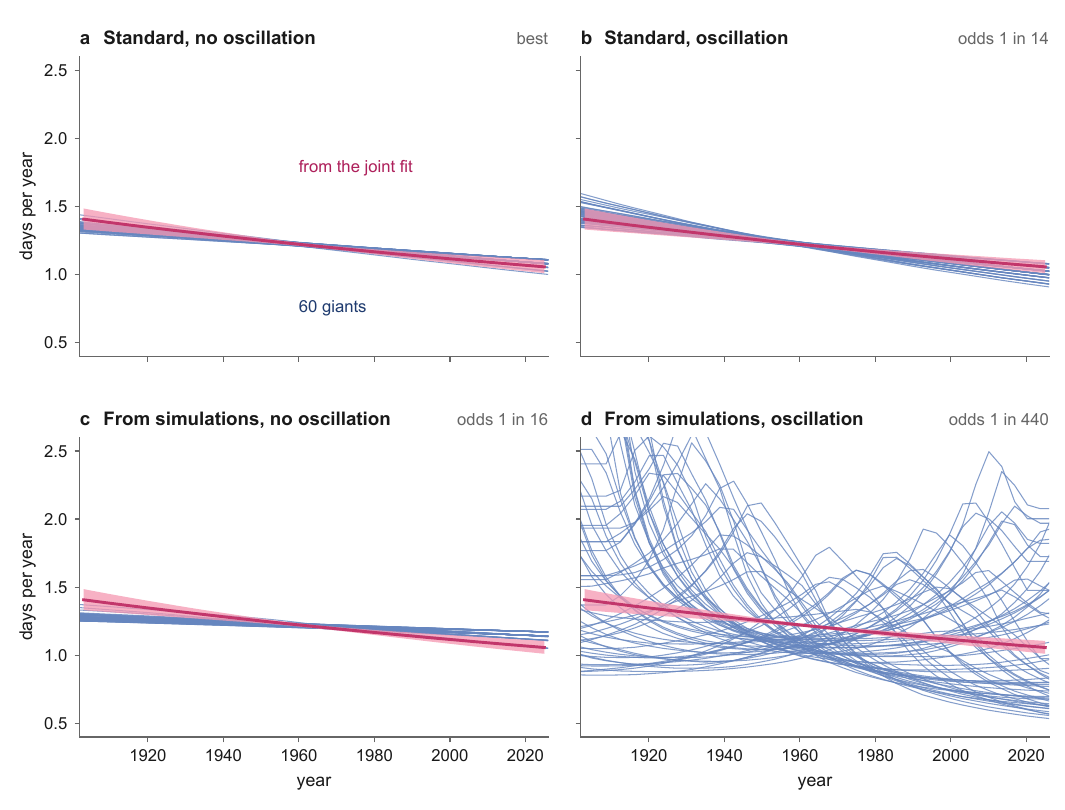}
\caption{Tidally excited oscillations of the giant. Decay rate of 60 of the model giants (blue), each at the strength that fits the eclipses best, against the decay rate from the fit (red, 68\% range).
The giant follows the tidal potential at once (a, c) or keeps oscillating (b, d), with the dissipation of the standard formula (a, b) or the weaker dissipation from simulations (c, d).
Odds are relative to panel (a) for the times of the 22 eclipses.
They are no evidence against oscillations (Section~\ref{sec:oscillations}).}
\label{fig:ringing}
\end{figure}

Tidally excited oscillations could raise the value from simulations to 3.1 times the observed rate, and our test against the eclipse times is too weak to exclude them (Section~\ref{sec:oscillations}, Figs.~\ref{fig:tides} and~\ref{fig:ringing}).

Material can also rise slowly from the side of the giant facing the hot component, act on it like the lagging bulge, and fall back within a few months.
In calculations such material, which breaking tidal waves can lift \citep{MacLeod2022}, always shrinks and circularises the orbit \citep{Sepinsky2010}.
We include it in the tide, because our data do not constrain it separately.

BX~Mon needs a strong tide for either radius (Fig.~\ref{fig:tide}a).
For 238~$R_\odot$ and without lifted material, it has to be 1.5 (1.1 to 2.1) times as strong as the standard formula, or about 1.0 times with the higher orders, whereas the eccentric orbits in the LMC \citep{Nie2017} allow about 0.01, and those of the descendants of nearby AGB stars \citep{Decin2026} at most about 0.055.
The standard theory thus describes BX~Mon at this radius but overestimates the tide in those giants.
One difference is the distance: at periastron most of them are more than three of their own radii from their companions today, and the giant of BX~Mon only 1.7.
The tide may therefore strengthen when a giant is about as large as its Roche lobe, where the linear theory of small tides no longer holds.
The increase would have to be steep, because two of the Magellanic giants already fill 0.9 of their Roche lobes.

\subsection{Tidal formulas}
\label{sec:formulas}

The rate of the standard formula \citep{Hut1981,Hurley2002} scales with
\begin{equation}
\frac{k_2}{T}=\frac{2}{21}\,\frac{f_{\rm conv}}{\tau}\,\frac{M_{\rm env}}{M},\qquad
\tau=0.4311\left[\frac{M_{\rm env}R_{\rm env}\left(R-\frac{1}{2}R_{\rm env}\right)}{3L}\right]^{1/3}{\rm yr},
\label{eq:hurley}
\end{equation}
where $k_2/T$ is the apsidal constant divided by the timescale of tidal dissipation.
$M=m_1$, $R$ and $L$ are the mass, radius and luminosity of the giant in solar units, $M_{\rm env}$ and $R_{\rm env}$ the mass and depth of its envelope, and $\tau$ is the convective turnover time in this formula.
We took $R_{\rm env}=R$, the mass outside the core as $M_{\rm env}$, and $L$ from the radius and the effective temperature (about 6,700~$L_\odot$ for 238~$R_\odot$).
The factor $f_{\rm conv}$, which lowers the dissipation for fast tides, is 1 here by the rule of \citet{Hurley2002}, because the giant rotates nearly synchronously.
This formula contains only the part of the tide with spherical-harmonic degree 2.
The formula used for planets \citep{Mustill2012} is 1.39 times stronger for the same star if the tide is slow.
But it lowers the dissipation for each fast harmonic of the orbit, and for BX~Mon it gives 1.33 times the rate of the standard formula.
For the higher orders we added the degrees 3 to 6 of the equilibrium tide (the shape of a giant that follows the tidal potential at once), with the ratio to degree 2 that the same turbulent viscosity gives in our model giants.
They raise the rate by a factor of 1.5.
We summed over the harmonics of the eccentric orbit, and we checked the sum of degree 2 against the closed equations of \citet{Hut1981}.
The rate depends mostly on the distance: with the same strength, shape and rotation, a periastron distance of 3.1 radii of the giant would make the decay about 140 times slower, and a circular orbit synchronised with the giant would not decay.

For the dissipation from simulations \citep{Esseldeurs2024} the energy loss is integrated through the envelope with a turbulent viscosity $\nu=V\Lambda\,F(x)$, where $V$ and $\Lambda$ are the convective velocity and the mixing length, $x=\omega\Lambda/V$ is the angular frequency $\omega$ of the tide times the turnover time, and, following \citet{Duguid2020},
\begin{equation}
F(x)=\begin{cases}5 & x<0.01\\ \frac{1}{2}x^{-1/2} & 0.01\le x\le5\\ \frac{25}{\sqrt{20}}x^{-2} & x>5.\end{cases}
\label{eq:friction}
\end{equation}
The products of tidal frequency and turnover time in Section~\ref{sec:earth} are $x$ at the depth below which half of the energy is lost.
For tides much faster than the turnover, other simulations find almost no fall with frequency \citep{Terquem2026,ZhouLai2026}, so they differ from this law mainly at higher frequencies than those in BX~Mon.
The envelopes are our own models with a mixing length of 1.931 pressure scale heights as in \citet{Esseldeurs2024}, and we repeated the calculation with the tidal strengths that these authors published for their models.
Our code reproduces these for a giant of 1~$M_\odot$ on the red giant branch within 10\% between 21 and 118~$R_\odot$ and within 15\% up to 175~$R_\odot$.
For the MESA star the rate is 0.98 times that of our model giant of the same mass and radius.
All tides are computed for January 2023 for 3,000 posterior samples with a core of 0.45 to 0.70~$M_\odot$, and each is divided by the decay rate of the same sample.
The quoted ranges contain the uncertainties of these inputs but no uncertainty of the theory, which was made for tides that are small compared with the star.

\citet{Decin2026} measure tides in units of the calibration on star clusters \citep{Verbunt1995}.
In these units the observed rate needs a tide of 2.7 (2.0 to 3.8) units, or about 7 if the giant has the radius from its brightness.
With the dissipation from simulations \citet{Decin2026} expect 0.1 to 0.5~units for such giants, and the wide orbits of the descendants of their giants need at most about 0.1.
This limit includes the time in which the giants still grow.
One such unit is 0.55 times the standard formula here.
The strength of 0.01 of \citet{Nie2017} is in units of the standard formula, and it is a trial value that describes the nine eccentric orbits on which it was tested, if all had an initial eccentricity of 0.99.
These nine giants, by their published sizes, are 2.6 to 4.1 of their own radii from their companions at periastron (median 3.1) and fill 0.61 to 0.94 of their Roche lobes there.
The cluster scale contains only the part of degree 2.
With the higher orders BX~Mon needs about 2~units.

\subsection{Oscillations of the giant}
\label{sec:oscillations}

We computed the linear response of 119 model giants to the tide of the eccentric orbit, for the degrees 2 to 5 and with an irrotational flow.
For the row with oscillations in Fig.~\ref{fig:tides} we used 98 more.
The giants were drawn from the masses and the radius of a preliminary fit, which differ from the final values by less than half the uncertainty.
The dissipation was either that of the standard formula or that of equation~(\ref{eq:friction}), and the giant either followed the tidal potential at once (equilibrium tide) or was free to oscillate (dynamical tide).
Figure~\ref{fig:ringing} shows 60 of them.
Each case was followed back to 1903 and compared with the 22 eclipses, with the reference time and the period free and with an uncertainty of 0.5 in the natural logarithm of the strength.
The odds are averages over the stars, relative to the dissipation of the standard formula without oscillations.
The dissipation from simulations without oscillations has odds of 1 in 16, mostly because its strength has to be raised.
With oscillations it has odds of about 1 in 440 (260 to 1,350 for other random samples of the giants), but 1 in 18 without the two oldest eclipses.
For simulated eclipse times with oscillations the test prefers a giant without them in most cases, so we do not use these odds as evidence against oscillations.

\section{Past and future of the orbit}
\label{sec:future}

\subsection{Circularisation and future of the orbit}
\label{sec:integration}

Orbital energy is lost at periastron, so the apastron distance shrinks while the periastron distance hardly changes at first.
The period decay therefore implies that $e$ decreases, for a tide and for mass transfer at periastron alike \citep{Sepinsky2007,Sepinsky2010}, although we have not measured this change itself.
As far as we know this is the first evidence from orbital decay that a red giant binary is circularising, as theory predicts.
If the tide acts alone and the giant keeps its radius, $e$ was 0.41 in 1905 and will fall below 0.1 in about 1,100~yr, and the period will settle near 860 (790 to 920)~d (Fig.~\ref{fig:tide}c).
If the giant overflows its Roche lobe steadily before then, the hot component may instead end inside its envelope \citep{Decin2026}.

The weakening of the tide by 18\% from 1907 to 2023 (Section~\ref{sec:tide}) follows from the equations for the semi-major axis, the eccentricity and the rotation of the giant, integrated backwards from today with a moment of inertia of $0.10\,MR^2$.
For the future orbit the strength was set to the observed rate of 2023 and the rotation to 0.89~rotations per orbit.
The same integration run backwards gives a period of 1,387~d in 1905, against 1,392 measured.
The final period follows from the angular momentum of the orbit and the giant alone, because a circular orbit synchronised with the giant no longer changes.
It is 859~d for the posterior samples and 863 for the medians, and the range of 790 to 920 comes mostly from the poorly known rotation of the giant.
On the way the period falls to about 840~d and then rises a little, because the giant, which by then rotates slightly faster than the orbit, returns angular momentum to it.

\subsection{The past of the orbit}
\label{sec:past}

It is not known why the tide of BX~Mon is so strong today, but a tide this strong cannot have acted for long, because it spins up the giant, and at the observed rate the measured rotation is reached from rest in 400 to 1,000~yr.
A model star of 2~$M_\odot$ is within a tenth of 238~$R_\odot$ for only about 400~yr after a thermal pulse, a short burst of helium burning.
But such a recent expansion does not explain the eccentric orbit, because the giant would have circularised it while still smaller.
With the tide alone, the orbit is still eccentric today only if its initial eccentricity was above 0.97, for a tide as strong as today in units of the formula, or near 0.87 for one three times weaker, or if the tide was weaker still (see below).

We integrated the orbit along the evolutionary track of the MESA star, whose radius we scaled by 1\% so that it ends with 238~$R_\odot$.
The initial orbit had today's periastron distance, and the tide was the only process that changed the orbit.
The rotation of the giant followed the angular speed of the hot component at periastron, scaled to the rotation of today.
The scaled star reaches 237~$R_\odot$ at its fourth thermal pulse, where it stays above 90\% of this radius for about 420~yr, and again at the fifth, 126,000~yr later, where we ended the calculation.
But it has more than 180~$R_\odot$ for about 34,000~yr before the fifth pulse.
With the strength of the tide that BX~Mon has today, an orbit with an initial eccentricity of 0.6 to 0.97 is circular when the star reaches today's radius, and one with 0.99 still has about 0.9.
The measured eccentricity is reproduced for an initial value near 0.87 if the tide was 0.3 times as strong, and near 0.69 if it was 0.1 times as strong.
An orbit that ends with both the measured eccentricity and today's period would have to be more eccentric still at the beginning.
An even weaker tide leaves an ordinary orbit eccentric as well.
A test with published tracks of 1.2 to 3.6~$M_\odot$ \citep{Choi2016} gave the same result.
Mass transfer at periastron, a wind and an earlier phase of mass transfer, which the low mass of the hot component suggests, are left out here.

The rotation of the giant gives a second timescale.
With the moment of inertia of the MESA star, $0.104\,MR^2$, solid-body rotation, a constant radius and the observed rate, the tide would have brought the giant from rest to 0.67, 0.89 and 1.1 rotations per orbit in 430, 690 and 1,020~yr.
Here the strength was set once, for 0.89 rotations, and the orbit was followed backwards together with the rotation.
A giant that rotated before, or that loses rotation with its wind, changes these numbers.

\subsection{The Earth and the Sun as a red giant}
\label{sec:earth}

The dissipation depends on the tidal frequency times the convective turnover time.
An eccentric orbit raises tides at several frequencies \citep{Dewberry2025}, and in BX~Mon four of these cause about 80\% of the predicted decay, with products of 0.6, 1.2, 1.7 and 2.2, against 1.2 to 1.6 for the Earth around the red giant that the Sun will become (Fig.~\ref{fig:tides}b), so BX~Mon could test the dissipation in the range that matters for the Earth.
Without oscillations, the dissipation from simulations gives a third of the observed rate, and the formula for planets \citep{Mustill2012} roughly matches it (Table~\ref{tab:tides}).
In recent models the Earth survives only with the former \citep{Esseldeurs2026}.
BX~Mon alone cannot decide between the two until the radius of its giant and the effect of oscillations are better known.

\section{Conclusions}
\label{sec:conclusions}

The orbital period of BX~Mon fell by a tenth from 1905 to 2023, which is the fastest sustained decay known in any binary star not about to merge or disturbed by a third star.
Of the mechanisms that we tested, only the tide on the giant, including lifted material that falls back, can explain most of it.
The decay is fast because the orbit is eccentric and the companion comes within about two radii of the giant, and it implies that the orbit is becoming circular.
Standard theory gives 0.3 to 1.0 times the observed rate, depending on the radius of the giant, so this radius and the effect of oscillations have to be known better.
It is not known why this tide is so much stronger than in other luminous giants, or how the orbit stayed eccentric.
The eclipses of 2028, 2032 and 2035 will show how the decay goes on.
The tide of a red giant can shorten an orbital period by up to a tenth within a century, and it partly decides which planets survive, including the Earth.

\section*{Data availability}

The plates and the DASCH light curves are available from the Harvard Plate Stacks, the plates of Bamberg and Hamburg from the APPLAUSE archive \citep{Enke2024}, and the modern light curves, spectra and positions from the public archives named above.
The ARAS spectra are at \url{https://aras-database.github.io/database/}, and the FEROS spectra are from ESO programme 074.D-0114(A).
The eclipse times and the orbit are given in Tables~\ref{tab:eclipses} and~\ref{tab:orbit}.
The photometry of the old eclipses (404 images measured by us and 929 catalogue values, 24 of them upper limits), the 1,220 values of Fig.~\ref{fig:fold}, the velocities of both stars, the band strengths, and the times of mid-eclipse, ingress and egress that enter the fit will be released as machine-readable tables with the published paper.

\section*{Code availability}

The analysis code is available to anyone from the corresponding author on reasonable request.

\section*{Acknowledgements}

We thank the AAVSO observers, above all J.~R.~Foster, F.-J.~Hambsch and F.~Sims, for their photometry, and the observers of the ARAS database for their spectra (Guarro, Eldridge, Sims, Luckas, Teyssier, Foster, Campos, Boyd, Cejudo, Boubault, Somogyi, Shank, Fricker, Graham, Franco, Lemoult, Montier and Dubovsk\'y).
This work has made use of data provided by Digital Access to a Sky Century @ Harvard (DASCH), which has been partially supported by NSF grants AST-0407380, AST-0909073, and AST-1313370.
Work on DASCH Data Release 7 received support from the Smithsonian American Women's History Initiative Pool.
We also used data from \textit{Gaia} (ESA, processed by DPAC), APPLAUSE, SDSS-IV, 2MASS, WISE, the VLA Sky Survey and ESO.
Anthropic's Claude assisted in the analysis and in preparing the manuscript.
The authors directed the work, checked all results and take full responsibility for them.

\clearpage
\appendix

\section{The old dips as eclipses}
\label{app:dips}

\citet{Leibowitz2011} judged it very unlikely that the dips are eclipses, from Mayall's magnitudes and visual estimates of 1972 to 2009.
The broad maximum after each periastron has another cause, but the dips are eclipses.
In 2022 the flux in the $g$ band fell by more than a factor of ten within about a month and then stayed within 0.4~mag for 150~d.
In 2025 the star faded by 3.7~mag in $B$, 3.0 in $g$ and 2.6 in $V$, as expected when the cool giant covers the hot component.
The ultraviolet flux had also dropped on 1~December 1990 \citep{Dumm1998}, 39~d after a mid-eclipse of our fit.

No spectrum taken inside a dip before 1954 is known, so the old dips are identified as eclipses by their photometry.
The magnitudes of 1893 to 1989 cover 886 nights.
The hot component also fades intrinsically, to $B=13.0$ to 13.4 on 15 of these nights more than 100~d from mid-eclipse.
Of the 38 nights on which the star is at $B=13.4$ or fainter, 37 lie within 100~d of mid-eclipse.
The old dips have the brightness of the giant alone.
Their light curve alone, without any knowledge of when an eclipse is due, gives a common duration of 159 to 195~d (95\%), and together with the period law $177\pm5$~d, against 176~d today.
If the orbit had kept a constant period in step with the modern velocities, at least 22 of 25 separate dates in a dip (nights within 8~d counted once) would lie more than 100~d from an eclipse.

\section{The number of orbits}
\label{app:number}

The eclipses of 1929 to 1951 follow each other with a single gap (1936).
If the period is at most a cubic function of the number of the orbit, any other number of orbits across the years with few plates misses at least one eclipse by more than 200~d.
The published light curve of BX~Mon has a gap from March 1940 to February 1972, in which a switch between two periods was suggested \citep{Leibowitz2011}.
As far as we know, no magnitudes of BX~Mon from plates of these years had been published.
The eclipses of 1940, 1944, 1947 and 1951 fall in this gap and are used in the fit.
Between 1951 and 1976 the eclipses of 1962 and 1966 are seen on plates of the Bamberg and Hamburg observatories \citep{Enke2024}, with large uncertainties, and lie within $1\sigma$ of the fit.

\section{The light curve without eclipse times}
\label{app:light}

In a separate measurement we fitted all blue photometry of 1888 to 2026 with one model that contains a mean level, a wave with the orbital period, slow irregular changes and an eclipse, without timing any single eclipse.
The period decays by $4.3\pm0.1$~d per orbit in this fit, which is 1.2~d~yr$^{-1}$.
The plates before 1954 alone give $4.3\pm0.5$ and the photometry after 1980 alone $4.0\pm0.2$~d per orbit.
Per year these are $1.16\pm0.14$ and $1.16\pm0.06$~d, so the two halves are too short to show a slowing.
The fit to the whole light curve with the period law of equation~(\ref{eq:clock}) also prefers a slowing.
But the best exponent lies anywhere between $k=1.8$ and 4.2 in ten versions of the light-curve model, because the photometry of the first decades allows more than one solution.
We therefore do not use the light curve alone as evidence for the slowing.
To estimate the false-alarm probability we used a faster version, in which every decade has its own mean level and wave.
In it a decaying period improves the log-likelihood by 456 over a constant one, and by at most 11.1 in 1,000 simulated light curves with a constant period.

\section{Velocities and the period}
\label{app:velocities}

The radial velocities of 1988 to 2026 give a period of $1{,}265\pm2$~d for a mid-epoch of 2007, where the fit gives 1,265.5~d.
Within these years they give a change of $-1.1\pm1.9$~d per orbit, which agrees with the eclipses and with a constant period.
With the ten values of Section~\ref{sec:velocities}, read from the figure of \citet{Brandi2009}, the change is $-4.5\pm1.7$~d per orbit, and the eclipses give about $-4.2$.
The period of $1{,}290\pm5$~d published for velocities up to 2009 \citep{Brandi2009} is longer than the mean period of the fit in the same years (1,274.5~d) by three times its uncertainty.
We find 1,287~d with a constant period from ten of these velocities and the older ones used there \citep{Dumm1998,Fekel2000}.
Velocities simulated from our decaying orbit on the same dates, with a velocity noise of the giant of 0.6 to 1.1~km~s$^{-1}$, give 1,287~d or more in at most 3\% of the cases, and we have no explanation for this difference.

\section{Apsidal motion that follows from the radius of the giant}
\label{app:turn}

In a further fit the apsidal motion is not a free parameter but follows from equation~(\ref{eq:turn}) for the radius, the eccentricity and the masses of each posterior sample, with $k_2$ between 0.037 and 0.052, the range of our model stars.
The radius of the giant then falls from 238 to 231 (217 to 244)~$R_\odot$, which is 2 ($-1$ to 5)\% inside the Roche lobe at periastron.
The time from one eclipse to the next stays the same as in the joint fit, and the slowing ($k=3.1$, 2.4 to 3.9) changes by less than its uncertainty.
The standard formula as published gives 0.43 (0.32 to 0.58) times the observed rate in this fit, so the tide would have to be 2.3 times as strong as the formula.
A smaller giant reduces the disagreement about the apsidal motion but does not remove it.
The fit is worse than the one with free apsidal motion by 3 to 4 in the log posterior probability, because it needs eclipses of 162~d before 1952, where the fits with free apsidal motion give 172 to 177.
With the non-blind photometry the radius is 233~$R_\odot$ and the fit is worse by 1 to 2.
If the prediction is raised by a factor of 1.2 to 1.5 for the higher orders of the tide and its frequency, the radius is 229 to 233~$R_\odot$ and the fit is worse by 2 to 6.
The duration of the eclipses today keeps the giant from becoming much smaller.
The radius changes by less than half its uncertainty and this fit is the worse one, so we keep the radius of the joint fit.
A giant with its mass more centrally condensed than in our models, or one that was larger around 1940, would also explain the missing apsidal motion.

\section{Other causes of a changing period}
\label{app:causes}

Apsidal motion also shifts the eclipses, while the orbital period stays the same.
With a constant period this fails, with $\chi^2/{\rm d.o.f.}$ of about 3,900/18 at the measured eccentricity and 1,550/18 at $e=0.6$.
As a part of the observed change it is limited to 0.1~d per orbit, because the duration of the eclipses would change as well.
One sudden change of an otherwise constant period fails with $\chi^2/{\rm d.o.f.}=320/18$.
A third star that moves the binary towards us would change the arrival of the eclipses, but the velocity of the binary would have to change by 31,000~km~s$^{-1}$.
In a magnetic cycle the giant would have to change its quadrupole moment by $0.09\,MR^2$, where its whole moment of inertia is about $0.10\,MR^2$.
\end{document}